\documentclass[final,5p,times,twocolumn]{elsarticle}

\usepackage{amssymb}
\usepackage{amsmath}
\usepackage{bm}
\usepackage{mathrsfs}
\usepackage{textcomp}
\usepackage{placeins}
\usepackage{comment}
\usepackage{natbib}
\biboptions{sort&compress}
\usepackage{setspace}
\usepackage{siunitx}
\usepackage[
  colorlinks=true,
  linkcolor=blue!50!black,
  citecolor=blue!50!black,
  urlcolor=blue!50!black
]{hyperref}

\renewcommand{\eqref}[1]{\textup{{\normalfont Eq.~(\ref{#1}}\normalfont)}}

\newcommand{\figref}[1]{\textup{{\normalfont Fig.~\ref{#1}}\normalfont}}

\journal{Extreme Mechanics Letters}

\begin{document}

\begin{frontmatter}

\cortext[cor1]{Corresponding author. E-mail address: tarumi.ryuichi.es@osaka-u.ac.jp (R. Tarumi).}

\title{Twist Redistribution and Mechanical Work Driven by Traveling Growth in a Pre-Twisted Self-Oscillating Gel
}

\author[a]{Shunsuke Kobayashi}
\author[a]{Go Taguma}
\author[b,c,d]{Yuhei Yamada}
\author[b,c,d]{Shingo Maeda}
\author[a]{Ryuichi Tarumi{$^{*}$}}

\address[a]{Graduate School of Engineering Science, The University of Osaka, 1-3, Machikaneyama-Cho, Toyonaka, Osaka, 560-8531, Japan.}
\address[b]{Research Center for Autonomous Systems Materialogy (ASMat), Institute of Integrated Research, Institute of Science Tokyo, 4259, Nagatsuta-Cho, Midori-Ku, Yokohama, Kanagawa, 226-8501, Japan}
\address[c]{Department of Mechanical Engineering, Institute of Science Tokyo, 2-12-1 Ookayama, Meguro-Ku, Tokyo, 152-8552, Japan.}
\address[d]{Space Innovation, School of Engineering, Institute of Science Tokyo, 2-12-1 Ookayama, Meguro-ku, Tokyo 152-8552, Japan.}


\begin{abstract}
Belousov--Zhabotinsky (BZ) gels are self-oscillating materials in which chemical waves drive the propagation of swollen regions.
Pre-twisting allows this traveling swelling to generate local oscillatory rotation, but how twist is redistributed and whether the motion can produce net mechanical work remain unclear.
Here, we address these questions using a minimal continuum model of a pre-twisted BZ gel.
Finite element simulations with one-way coupling between a reaction--diffusion model and growth mechanics qualitatively reproduce the experimentally observed twist redistribution as a chemical wave travels along the gel.
It also shows that swelling-induced softening can reverse the local twist response.
A reduced analytical model yields a criterion for this reversal based on the competing effects of swelling-induced expansion and softening on torsional rigidity:
swollen regions gain twist when softening dominates and lose twist when expansion dominates.
Under the prescribed loading, torque depends primarily on local swelling, whereas rotation depends on the spatial distribution of swelling.
These distinct responses produce a torque--rotation loop, enabling net mechanical work extraction over each cycle.
These findings suggest that pre-strain, structural design, and boundary conditions can convert local isotropic material responses into directional motion and mechanical work, providing additional design freedom for soft actuators alongside the choice of responsive materials.
\end{abstract}

\begin{keyword}

Belousov--Zhabotinsky gel \sep Oregonator model \sep Mechanical work \sep Torsional deformation \sep Finite element analysis

\end{keyword}

\end{frontmatter}


\section{Introduction}
\label{Introduction}

Self-oscillating gels driven by the Belousov--Zhabotinsky (BZ) reaction undergo cyclic deformation without externally imposed periodic stimulation~\cite{zaikin_concentration_1970,yoshida_beating_1999}.
In these materials, known as BZ gels, the BZ reaction drives periodic changes in the oxidation state of a metal catalyst covalently bound to the polymer network.
These changes alter the hydrophilicity of the polymer chains, causing the gel to swell and deswell~\cite{yoshida_inphase_2000,sasaki_mechanical_2003}.
As the oxidized state propagates through the gel as a chemical wave, the associated swelling travels with it~\cite{maeda_peristaltic_2008}.
The resulting swelling wave can drive autonomous motion, making BZ gels promising materials for soft actuators that perform mechanical work on their surroundings~\cite{yoshimura_autonomous_2020}.

From a mechanical perspective, this traveling swelling can be represented as a growth field that changes the local stress-free state of the gel.
Growth mechanics provides a framework for relating these local changes to the shape and internal stress of a constrained body~\cite{goriely_mathematics_2017, xu_water_2020,chakrabarti_cusp_2021,yin_morphogenesis_2025,yavari_riemanncartan_2012,kobayashi_geometrical_2024,lucantonio_transient_2013,chester_finite_2015a,levin_selfoscillating_2020}.
Within this framework, BZ gels are particularly interesting because their growth field evolves autonomously both in space and time through the propagation of chemical waves.
Even under time-independent external conditions, this traveling growth field can continuously redistribute deformation and internal stress within the gel.

Although the local swelling of BZ gels is nearly isotropic and small in amplitude, pre-deformation and boundary constraints can convert it into large-amplitude motion.
For instance, pre-stretching increases the amplitude of the oscillatory displacement~\cite{maeda_large_2016}.
Yamada \textit{et al.} showed experimentally that a pre-twisted BZ gel rod with fixed ends exhibits large-amplitude oscillatory rotation of interior cross-sections as a chemical wave propagates along the rod~\cite{yamada_periodical_2022}.
Because the relative rotation of the two ends is fixed, an increase in twist in one region must be compensated by a decrease elsewhere.
To explain this redistribution, they proposed a linear torsion model in which swelling-induced softening~\cite{mao_contraction_2020} reduces the torsional rigidity of the oxidized region~\cite{yamada_periodical_2022}.
However, it remains unclear whether the swollen region gains or loses twist when material softening and cross-sectional expansion act simultaneously.
These effects make opposing contributions to the effective torsional rigidity, so softening alone does not determine the response.
A separate question is whether the resulting oscillatory rotation can deliver net mechanical work over a cycle.
Even large-amplitude rotation produces no net work if the forward and return strokes trace the same torque--rotation path.

In this study, we address these issues using a minimal continuum model of a pre-twisted BZ gel.
We use a reaction--diffusion model to generate the chemical wave and prescribe the resulting swelling as a local stress-free growth field~\cite{goriely_mathematics_2017,levin_selfoscillating_2020}.
Unlike fully coupled chemomechanical models~\cite{yashin_pattern_2006,yashin_modeling_2006,yashin_theoretical_2007,nemani_nonlinear_2024}, we neglect feedback from deformation to the chemical wave to isolate the mechanical roles of swelling, material softening, and boundary constraints.
Combining three-dimensional simulations with a reduced two-region model, we derive a criterion separating local over-twisting from untwisting through the competition between material softening and swelling-induced geometric changes.
We further show that, under the loading considered here, torque depends primarily on local swelling, whereas rotation depends on the nonlocal spatial distribution of swelling.
These distinct responses produce a torque--rotation cycle with nonzero enclosed area, enabling net mechanical work over a cycle.

\section{Growth mechanics modeling of BZ gels}

\subsection{Reaction--diffusion model for the BZ reaction}

We describe chemical wave propagation in the gel using a reaction--diffusion model with two-variable Oregonator kinetics~\cite{tyson_target_1980}.
The activator diffuses through the gel, whereas the oxidized catalyst is bound to the polymer network and has no diffusive flux relative to it.
Their dimensionless concentrations are denoted by $u$ and $v$, respectively.
With time and space scaled by $T_0$ and $X_0$, respectively, the reaction--diffusion equation for $\bm{w}=(u,v)$ takes the dimensionless form
\begin{align}
    \label{eq:oregonator}
        \frac{\partial \bm{w}}{\partial t}
        &=\bm{D} \Delta \bm{w}+\bm{H},
\end{align}
where $\Delta$ is the Laplace operator and $\bm{D}=\mathrm{diag}(1, 0)$ is the dimensionless diffusion coefficient matrix.
The term $\bm{H}$ represents the nonlinear reaction kinetics, defined by~\cite{tyson_target_1980}
\begin{align}
    \label{eq:oregonator reduced symbols}
        \bm{H} = \left(
            u(1-u) - \dfrac{fv(u-q)}{u+q},\ 
            \epsilon(u-v)
        \right).
\end{align}
Here, $\epsilon$, $q$, and $f$ are dimensionless parameters governing the reaction.
We impose a no-flux boundary condition on the entire boundary of the domain.
We neglect the polymer dependence of reaction kinetics included in gel-specific models~\cite{yashin_pattern_2006,yashin_modeling_2006,yashin_theoretical_2007} and evaluate diffusion in the undeformed configuration.
These approximations allow us to compare gel responses to the same chemical wave under different loading conditions and with different material parameters.
The resulting concentration field $v$ determines the local swelling prescribed in the growth mechanics model described below.

\subsection{Growth field and elastic deformation of BZ gels}

The propagating chemical wave changes the local stress-free state of the gel through concentration-dependent swelling.
We represent this swelling as a prescribed growth field and use growth mechanics to determine the resulting elastic deformation at mechanical equilibrium~\cite{goriely_mathematics_2017}.
Let $\Omega\subset\mathbb{R}^3$ denote the stress-free configuration of the gel at $u=v=0$, and let $\bm{X}=(X,Y,Z)\in\Omega$ denote the position of a material point in this configuration.
Motivated by the rapid swelling--deswelling response of microphase-separated BZ gels~\cite{maeda_large_2016}, we assume that swelling relaxes much faster than the local chemical state changes.
We therefore treat the isotropic growth field $g$ as an instantaneous function of $v$ and adopt the phenomenological relation $g=1+\alpha v$, where $\alpha$ controls the swelling magnitude.
The corresponding growth tensor is
\begin{align}
    \label{eq:swelling-deswelling inelastic deformation}
    \bm{A}= g\bm{I},
\end{align}
where $\bm{I}$ is the identity matrix.
The resulting local stress-free geometry is characterized by the material metric $\bm{G}=\bm{A}^{\top}\bm{A}=g^2\bm{I}$~\cite{goriely_mathematics_2017}.

Although \eqref{eq:swelling-deswelling inelastic deformation} describes the local stress-free swelling, spatial variations in swelling and boundary constraints generally prevent the gel from attaining a globally stress-free configuration.
Elastic deformation therefore accompanies the prescribed swelling.
Let $\bm{x}=(x,y,z)$ denote the current position of a material point, and let $\bm{u}=\bm{x}-\bm{X}$ denote its displacement.
In growth mechanics, the total deformation gradient $\bm{F}=\partial\bm{x}/\partial\bm{X}$ is decomposed as $\bm{F}=\bm{F}_E\bm{A}$, where $\bm{F}_E$ represents the elastic deformation.
We assume a hyperelastic constitutive response and formulate mechanical equilibrium using the principle of virtual work.
The right Cauchy--Green tensor for elastic deformation is defined as $\bm{C}_E=\bm{F}_E^{\top}\bm{F}_E$.
We adopt a compressible neo-Hookean strain energy density~\cite{yashin_pattern_2006}:
\begin{align}
    \label{eq:strain energy density}
    \mathcal{W} = \frac{g^s \mu_0}{2}
    (\mathrm{tr}\, \bm{C}_E - 3 - 2\ln{J_E}) + \frac{g^s \kappa_0}{2} (J_E - 1)^2,
\end{align}
where $\mu_0$ and $\kappa_0 = (2\mu_0 (1+\nu))/(3(1-2\nu))$ are the shear and bulk moduli at the initial state, $\nu$ is the Poisson's ratio, and $J_E=\det \bm{F}_E$ is the Jacobian of the elastic deformation.
We allow both moduli to vary with swelling to reflect the experimental observation that, at small strains, the BZ gel is softer in its oxidized, swollen state than in its reduced state~\cite{mao_contraction_2020,yamada_periodical_2022}.
We represent this dependence by the power-law factor $g^s$~\cite{goriely_mathematics_2017}, with $s<0$ describing softening and $s=0$ giving constant moduli.
Mechanical equilibrium requires the variation of the strain energy to equal the virtual work of the applied traction:
\begin{equation}
    \label{eq:WeakFormEquilibriumEquation}
    \int_\Omega \frac{\partial \mathcal{W}}{\partial \bm{F}}: \frac{\partial \delta \bm{u}}{\partial \bm{X}} \det \bm{A} dV - \int_{\Gamma_N} \bm{t}\cdot \delta \bm{u} dS = 0,
\end{equation}
where $\delta\bm{u}$ is an arbitrary admissible virtual displacement that vanishes on the displacement-prescribed boundary $\Gamma_D$.
The traction $\bm{t}$ is defined per unit reference area on $\Gamma_N$ and may depend on the current deformation, allowing follower loads to be included~\cite{wriggers_nonlinear_2008}.
The chemical wave propagates at approximately $\qty{0.02}{\milli\meter\per\second}$ in typical BZ gels~\cite{yoshida_beating_1999}, much more slowly than elastic waves.
Therefore, we treat the elastic deformation as quasi-static, assuming that the elastic body instantaneously reaches mechanical equilibrium for a given concentration field $v$.
Accordingly, the autonomous deformation induced by the BZ reaction is reproduced by a one-way coupling of the governing equations in Eqs. (\ref{eq:oregonator}) and (\ref{eq:WeakFormEquilibriumEquation}).

\subsection{Finite element formulation of autonomous deformation}

We discretize \eqref{eq:oregonator} in time using the backward Euler method.
Using a test function $\bm{h}$, we obtain the following time-discretized weak form under the no-flux boundary conditions:
\begin{equation}
    \label{eq:OregonatorWeakFormDiscretized}
    \int_\Omega
    \biggl\{
    (\bm{w}^{n+1}-\bm{w}^{n})\cdot \bm{h}+((\bm{D}\cdot\nabla \bm{w}^{n+1})\cdot \nabla \bm{h} - \bm{H}(\bm{w}^{n+1})\cdot \bm{h})\Delta t^n
    \biggr\}dV=0,
\end{equation}
where superscripts denote time-step indices, and $\Delta t^n=t^{n+1}-t^n$ is the time increment.
We discretize this equation and the mechanical equilibrium equation given in \eqref{eq:WeakFormEquilibriumEquation} in space using the finite element method.
In the mechanical weak form, we normalize both the strain energy density $\mathcal{W}$ and the applied traction $\bm{t}$ by the initial shear modulus $\mu_0$.
At each time step, we first solve the discretized reaction--diffusion equation for $\bm{w}^{n+1}$ and then use the resulting concentration field $v^{n+1}$ to determine the equilibrium deformation.

We solve the resulting nonlinear systems using the Newton--Raphson method.
At each Newton--Raphson iteration, the linearized system is solved using the generalized minimal residual method with a diagonal scaling preconditioner.
Following~\cite{yashin_theoretical_2007}, we set the Oregonator parameters to $\epsilon=0.354$, $q=9.52\times 10^{-5}$, and $f=0.7$.
The corresponding characteristic time, length, and diffusion coefficient are $T_0 \sim \qty{1}{\second}$, $X_0 \sim \qty{44}{\micro\meter}$, and $D_0=\qty{2e-5}{\centi\meter^2/\second}$, respectively.
The Poisson's ratio is set to $\nu=0.40$~\cite{hirotsu_softening_1991}.
The initial time increment is set to $\Delta t^{0}=5.0\times 10^{-3}$ and subsequently adjusted according to the number of Newton--Raphson iterations to ensure numerical stability.
The time increment is increased by a factor of 1.1 if convergence is achieved within two iterations and reduced by a factor of 0.5 if more than three iterations are required; otherwise, it remains unchanged.
Convergence is determined by the absolute residual of the governing equations, with a tolerance of $10^{-9}$.
We implement the numerical scheme in FEniCS~\cite{alnaes_fenics_2015,logg_automated_2012}.

\section{Results and discussion}

\subsection{Autonomous deformation under pre-stretch}

\begin{figure}[ht!]
    \centering
    \includegraphics[width=0.45\textwidth]{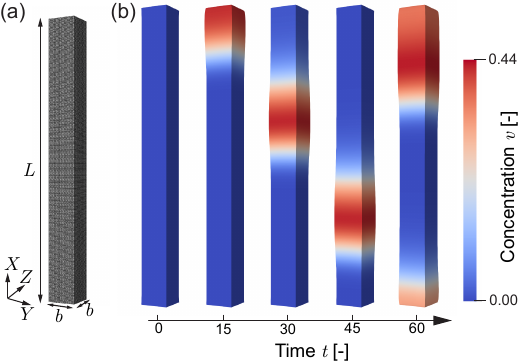}
    \caption{
        (a) Finite element discretization of the domain.
        (b) Autonomous deformation induced by the chemical reaction.
        The snapshots show that the swelling deformation occurs in the region with high values of $v$.
    }
    \label{fig1}
\end{figure}

We first examine the autonomous deformation of a pre-stretched BZ gel driven by the BZ reaction.
Figure \ref{fig1}(a) illustrates the domain $\Omega$ used for the finite element analysis.
Motivated by the corresponding experiment~\cite{yamada_periodical_2022}, we consider a rectangular parallelepiped domain $\Omega$ of length $L=90$ and a square cross-section of side length $b=9$, with the origin at the center of its lower end face.
The domain is discretized into a $300\times 10\times 10$ finite element mesh using first-order tetrahedral elements.
In what follows, the swelling coupling coefficient is taken as $\alpha=0.25$, unless otherwise stated.
We use $s=-5$ based on the comparison with uniaxial tensile data (see the Supplementary Material).
We apply a pre-stretch of 1.05 along the $X$-axis and then hold both ends fixed.
The same pre-stretch is applied in the pre-twisted simulations to suppress buckling, as discussed in Sec. 3.2.
To initiate a chemical wave at the top end ($X=L$), we initially set $u(L, Y, Z)=5.0\times 10^{-3}$, with $u=v=0$ elsewhere.

\begin{figure}[ht!]
\centering
\includegraphics[width=0.45\textwidth]{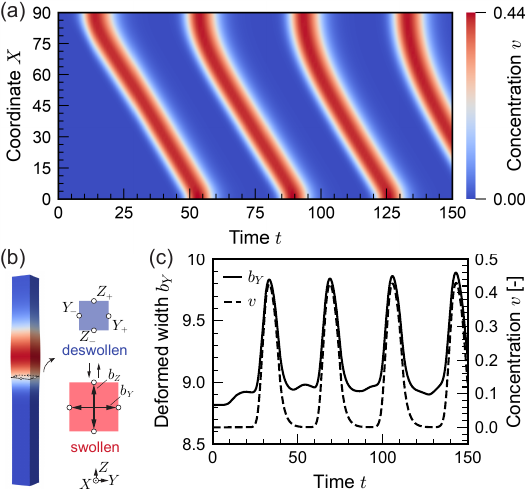}
\caption{
(a) Spatiotemporal distribution of the concentration field $v$ along the $X$-axis.
(b) Schematic of changes in the cross-sectional widths $b_Y$ and $b_Z$ at $X=L/2$ during swelling and deswelling.
(c) Time evolution of the width $b_Y$ (solid line, left axis) and the concentration $v$ (dashed line, right axis) at the central cross-section.
}
\label{fig2}
\end{figure}

Figure~\ref{fig1}(b) shows chemical waves repeatedly propagating from the top to the bottom of the gel, accompanied by local swelling and deswelling.
Figure~\ref{fig2}(a) shows the spatiotemporal distribution of the concentration $v$ along the $X$-axis.
Away from the top end, the high-$v$ band maintains an approximately constant width, while $v$ remains close to zero between successive waves.
These results show that the prescribed concentration-dependent growth field produces local swelling and deswelling that accompany the propagating chemical wave.

To characterize the mechanical response, we define the central cross-sectional width as $b_Y=\lvert\bm{x}(Y_+)-\bm{x}(Y_-)\rvert$, where $Y_{\pm}=(L/2,\pm b/2,0)$ (\figref{fig2}(b)).
As shown in \figref{fig2}(c), the width $b_Y$ oscillates nearly in phase with the concentration $v$.
The maximum width $b_Y$ is approximately \qty{10}{\percent} greater than the width $b$ in the reference configuration, consistent with $g-1\simeq 0.1$ at peak concentration.
We also confirmed that the width $b_Z$ measured between the points $Z_{\pm}=(L/2,0,\pm b/2)$ followed nearly the same time course as $b_Y$, indicating approximately isotropic swelling in the cross-sectional plane.
This response provides a reference for examining the effect of pre-twisting in Sec.~3.2.

\subsection{Autonomous deformation under pre-twisting}

\begin{figure*}[htbp]
\centering
\includegraphics[width=\textwidth]{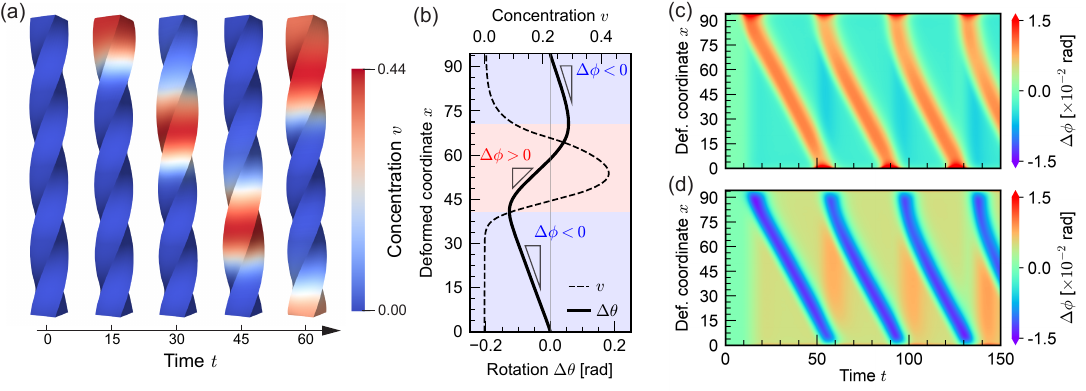}
\caption{
(a) Snapshots of autonomous deformation, showing the propagation of the chemical wave and the associated local twist.
(b) Spatial profiles of the change in rotation $\Delta\theta$ (solid line) and concentration $v$ (dashed line) at $t=30$.
Relative to the initial pre-twisted state, the high- and low-$v$ regions exhibit over-twisting ($\Delta \phi>0$) and under-twisting ($\Delta \phi<0$), respectively.
(c, d) Space-time diagrams of the change in twist per unit deformed length, $\Delta\phi$, for $s=-5$ and $s=0$, respectively.
}
\label{fig3}
\end{figure*}

We now investigate how pre-twisting affects the autonomous deformation of the BZ gel.
We impose a pre-stretch of 1.05 and a pre-twist of $\theta_0 = 2\pi$ by displacing the top end ($X=L$) along the $X$-axis and rotating it about that axis, while holding the bottom end ($X=0$) fixed.
Pre-stretching is important in this setup because the Poynting effect gives rise to a compressive axial force, leading to buckling~\cite{ciarletta_torsion_2014}.
We apply the pre-deformation using an explicit dynamic method and then solve \eqref{eq:WeakFormEquilibriumEquation} to obtain a static equilibrium configuration.
Starting from this equilibrium state, we simulate the BZ reaction and the resulting deformation while holding both ends fixed.
The numerical parameters and initial concentrations are the same as in the previous section.

Figure~\ref{fig3}(a) shows snapshots of the autonomous deformation.
A pronounced torsional deformation propagates along the gel with the chemical wave (Video~S1), qualitatively consistent with the experimental observations~\cite{yamada_periodical_2022}.
To quantify this response, we evaluate the change in cross-sectional rotation angle relative to the initial pre-twisted state, $\Delta\theta(t,x)=\theta(t,x)-\theta(0,x)$, where $x$ denotes the deformed axial coordinate.
Figure \ref{fig3}(b) shows the spatial profiles of $\Delta\theta$ and $v$ along the $x$-axis at $t=30$.
The fixed-end boundary conditions require $\Delta\theta$ to vanish at both ends, whereas it takes both positive and negative values in the interior.
Moreover, locations with similar values of $v$ can exhibit different values of $\Delta\theta$, indicating that the local concentration alone does not determine the rotation-angle change.
A clearer correlation with $v$ emerges when we examine the change in twist per unit deformed length, $\Delta\phi=\partial\Delta\theta/\partial x$.
Here, over-twisting ($\Delta\phi>0$) and under-twisting ($\Delta\phi<0$) refer to local twist per unit length greater than and less than that in the initial pre-twisted state, respectively.
In \figref{fig3}(b), regions with $v$ above approximately 0.1 exhibit over-twisting, whereas regions with lower $v$ exhibit under-twisting.
The local twist change is closely related to the concentration $v$.
By contrast, the rotation-angle change accumulates the change in twist between the fixed end and position $x$:
\begin{align}
    \Delta\theta(t,x)=\int_0^x \Delta\phi(t,\xi)d\xi.
\end{align}
Thus, $\Delta\theta$ is a nonlocal quantity and cannot be determined from the local concentration $v$ alone.
This distinction is important for understanding the mechanical work generated by the gel, as discussed in Sec. 3.4.

To examine the role of swelling-induced softening, we compare the cases $s=-5$ (with softening) and $s=0$ (without softening) in \eqref{eq:strain energy density}.
Figures \ref{fig3}(c) and (d) show the corresponding space-time diagrams of the local twist change $\Delta\phi$, respectively.
For $s=-5$, the swollen region exhibits over-twisting ($\Delta\phi>0$), whereas the rest of the gel exhibits under-twisting ($\Delta\phi<0$).
The region of over-twisting propagates with the chemical wave, and this pattern repeats periodically.
In contrast, the response is reversed in the absence of swelling-induced softening ($s=0$);
the swollen region exhibits under-twisting, whereas the remaining region exhibits over-twisting (see \figref{fig3}(d)).
These contrasting responses show that swelling-induced changes in elastic modulus can reverse the local twist response.

\subsection{Conditions for over- and under-twisting}
\begin{figure}[htbp]
\centering
\includegraphics[width=0.45\textwidth]{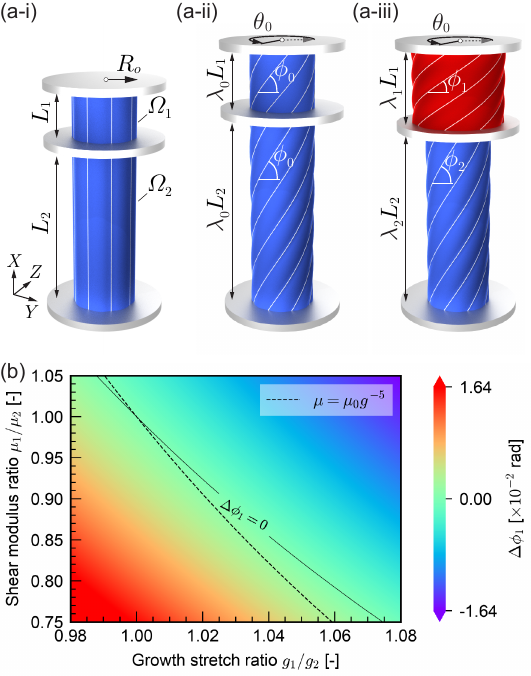}
\caption{
    (a) Schematic of the reduced model:
    (a-i) reference configuration, (a-ii) pre-twisted configuration, and (a-iii) equilibrium configuration after swelling.
    The plates schematically illustrate the end constraints and the idealized interface connector.
    (b) Change in local twist $\Delta \phi_1$ in domain $\Omega_1$ as a function of the shear modulus ratio $\mu_1/\mu_2$ and the growth stretch ratio $g_1/g_2$.
    The solid curve denotes $\Delta\phi_1=0$, corresponding to $\mu_1/\mu_2=(g_1/g_2)^{-4}$, and the dashed curve represents the softening law with $s=-5$.
}
\label{fig4}
\end{figure}

We introduce a reduced theoretical model to determine when swelling increases or decreases local twist in a pre-twisted rod.
For a smooth chemical wave, this criterion is difficult to derive because stretch and twist vary along the rod with swelling and stiffness.
To simplify the analysis, we assume a circular cross-section and approximate the concentration by a high value within the wave and a low value elsewhere.
The rod then consists of two cylindrical segments in series, $\Omega_1$ and $\Omega_2$, each with uniform swelling and stiffness set by its concentration $v_i$.
In the reference configuration, the segments have a common radius $R_o$ and lengths $L_1$ and $L_2$, respectively (\figref{fig4}(a-i)).
We use cylindrical coordinates $(R,\Theta, X)=(\sqrt{Y^2+Z^2}, \arctan(Y/Z), X)$.
After an axial pre-stretch $\lambda_0$ and an end-to-end twist $\theta_0$, the ends are held fixed at total length $l_0=\lambda_0(L_1+L_2)$ and twist angle $\theta_0$, with initial twist per unit deformed length $\phi_0=\theta_0/l_0$ (\figref{fig4}(a-ii)).
At equilibrium, the adjoining end faces $\gamma_1$ and $\gamma_2$ transmit the same axial force and torque, while the model allows their radial displacements to differ.
This idealization lets us omit the local transition in radius and treat each segment as uniformly stretched and twisted.

We introduce the swelling on this model via the growth mechanics framework.
As in Eq.~(\ref{eq:swelling-deswelling inelastic deformation}), the growth stretch in domain $\Omega_i$ is characterized by $g_i = 1+\alpha v_i$, and the corresponding material metric is then given by $\bm{G}_i=g_i^2\, \mathrm{diag}(1,R^2,1)$.
We describe the deformed configuration of each domain $\Omega_i$ by an axial stretch $\lambda_i$, a twist per unit deformed length $\phi_i$, and a radial deformation $r_i=r_i(R)$.
Accordingly, the deformed coordinates can be written as $\bm{x}_i=(r_i, \Theta+\phi_i\lambda_i X, \lambda_i X)$.
The deformation gradient $\bm{F}_i$ and the metric $\bm{g}_i$ of the deformed configuration are then given by
\begin{align}
    \bm{F}_i =
    \begin{pmatrix}
        dr_i/dR & 0 & 0 \\
        0 & 1 & \phi_i \lambda_i \\
        0 & 0 & \lambda_i
    \end{pmatrix},\quad
    \bm{g}_i = \mathrm{diag}(1, r_i^2, 1).
\end{align}
The fixed-end boundary conditions keep the total length and total angle of twist constant, giving constraints
\begin{align}
    \label{eq:length conservation}
    l_0=&{}
    \lambda_1 L_1 + \lambda_2 L_2,
    \quad
    \theta_0=
    \phi_1 \lambda_1 L_1 + \phi_2 \lambda_2 L_2.
\end{align}
Accordingly, the initial twist $\phi_0$ can be expressed as a length-weighted average of $\phi_1$ and $\phi_2$: $\phi_0=\phi_1 \lambda_1 L_1/l_0 + \phi_2 \lambda_2 L_2/l_0$.
If $\phi_1>\phi_2$, this average lies strictly between them, so
$\phi_1>\phi_0>\phi_2$ and hence
\begin{align}
    \label{eq: sign of change of twist density}
    \Delta \phi_1>0>\Delta \phi_2,
\end{align}
where $\Delta\phi_i=\phi_i-\phi_0$ is the change in twist in $\Omega_i$ relative to the initial twist.
The fixed-end constraint therefore requires over-twisting in one domain ($\Delta\phi_1>0$) to be accompanied by under-twisting in the other ($0>\Delta\phi_2$).

To determine the equilibrium twist distribution, we model each domain $\Omega_i$ as an incompressible neo-Hookean solid.
From the elastic incompressibility condition $J_i=\sqrt{\det\bm{g}_i/\det\bm{G}_i}\det\bm{F}_i=1$, we obtain the radial coordinate in the deformed configuration as $r_i=g_iR\sqrt{g_i/\lambda_i}$.
Accordingly, the Cauchy stress can be written in terms of the pressure $p_i$ as $\bm{\sigma}_i=\mu_i \bm{F}_i\bm{G}_i^{-1}\bm{F}_i^{\top} - p_i \bm{g}^{-1}_i$, where $\mu_i$ is the shear modulus of the domain $\Omega_i$.
Solving the equilibrium equation, $\mathrm{div}\; \bm{\sigma}_i=\bm{0}$, under the traction-free boundary condition on the cylindrical lateral surface, $\bm{\sigma}_i\cdot \bm{n}|_{r=r_i(R_o)}=0$, we obtain the pressure as $p_i=\mu_i (g_i/\lambda_i)+\mu_i(\lambda_i/g_i)^2(r_i^2(R_o)-r_i^2)\phi_i^2/2$.
The axial force and torque at the end face $\gamma_i$, defined by $N_i=\int_{\gamma_i}\sigma_{i,xx} r_i dr_i d\theta$ and $M_i=\int_{\gamma_i}\sigma_{i,\theta x}r_i^2 dr_i d\theta$, are expressed as follows:
\begin{align}
    \label{eq: axial force and torque}
    N_i =&{} \mu_i A_i \left(
    -\frac{g_i^2}{\lambda_i^2} + \frac{\lambda_i}{g_i}
    \right) - \frac{\mu_i I_i \phi_i^2}{2},\quad
    M_i =\mu_i I_i \phi_i,
\end{align}
where $A_i=\pi (g_i R_o)^2$ and $I_i=\pi (g_i R_o)^4/2$ are the cross-sectional area and the polar second moment of area associated with the local stress-free swollen configuration.
The four unknown parameters are then determined by axial force balance $N_1=N_2$, torque balance $M_1=M_2$, and the fixed-end constraints in \eqref{eq:length conservation}.
The sign of the twist change can be determined from torque balance and the fixed-end constraints without solving for the axial stretches.
Since $M_i=\mu_i I_i\phi_i$, the domain with lower effective torsional rigidity $\mu_i I_i$ has the larger twist $\phi_i$.
Equation~(\ref{eq: sign of change of twist density}) then requires over-twisting in this domain and under-twisting in the other.
The boundary between over-twisting and under-twisting occurs when the two domains have equal effective torsional rigidities, $\mu_1 I_1=\mu_2 I_2$.
Since $I_i\propto g_i^4$, this condition gives
\begin{equation}
    \label{eq:twist-boundary}
    \frac{\mu_1}{\mu_2}=\left(\frac{g_1}{g_2}\right)^{-4}.
\end{equation}
For the adopted softening law $\mu_i=\mu_0g_i^s$, the effective torsional rigidity scales as $\mu_i I_i\propto g_i^{s+4}$.
This relation indicates that the swelling-induced expansion increases torsional rigidity through $I_i$, whereas material softening reduces it through $\mu_i$.
For $g_1>g_2$, the more swollen domain $\Omega_1$ therefore undergoes over-twisting when $s<-4$, where softening dominates, and under-twisting when $s>-4$, where expansion dominates.
At $s=-4$, the two effects balance and neither domain changes its twist.

Using torque balance and the fixed-end constraints, we eliminate $\lambda_1$, $\phi_1$, and $\phi_2$ from $N_1=N_2$ and solve the resulting nonlinear equation for $\lambda_2$ numerically.
We set $R_o=4.5$ so that the cylinder diameter matches the cross-sectional side length in Sec.~3.2, and use the same pre-stretch $\lambda_0=1.05$ and pre-twist $\theta_0=2\pi$.
The reference lengths $L_1=20$ and $L_2=70$ are chosen based on the spatial profile of $v$ in the numerical results.
Figure~\ref{fig4}(b) shows the resulting distribution of $\Delta\phi_1$ in the $(g_1/g_2,\mu_1/\mu_2)$ plane, with the zero contour following the analytical boundary in \eqref{eq:twist-boundary}.
At a fixed growth stretch ratio, decreasing the modulus ratio increases $\Delta\phi_1$, whereas increasing the growth stretch ratio at a fixed modulus ratio decreases it.
For $g_1/g_2>1$, the $s=-5$ softening law (dashed curve) lies in the over-twisting regime, while the constant-modulus case $s=0$ ($\mu_1/\mu_2=1$) lies in the under-twisting regime.
These predictions explain the contrasting responses obtained in the finite element simulations in Figs.~\ref{fig3}(c) and (d).
Therefore, within the present model, over-twisting of the swollen region requires material softening to outweigh the swelling-induced increase in the geometric contribution to torsional rigidity.

\subsection{Evaluation of extractable mechanical work}

\begin{figure*}[ht!]
\centering
\includegraphics[width=\textwidth]{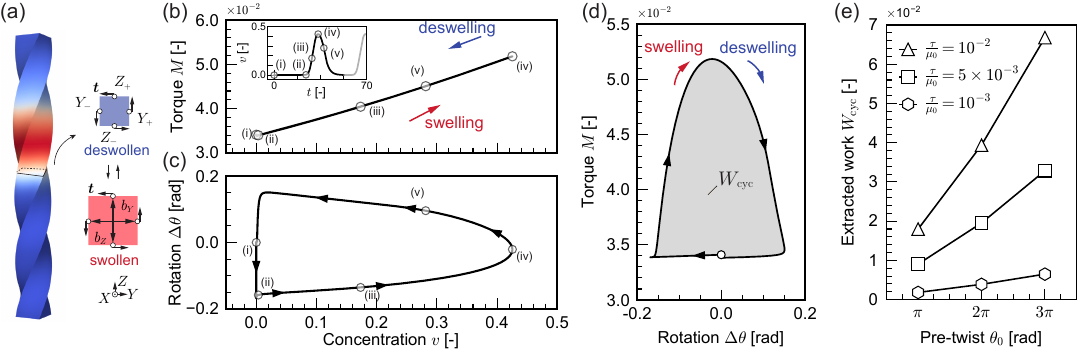}
\caption{
(a) Schematic of the two pairs of the opposing surface tractions applied to patches centered at $Y_{\pm}$ and $Z_{\pm}$.
(b) Torque $M$ and (c) change in rotation angle $\Delta\theta$, each plotted against the local oxidized catalyst concentration $v$ for $\tau/\mu_0=10^{-3}$ and a pre-twist angle of $\theta_0=2\pi$.
The markers (i)--(v) in (b) and (c) correspond to the times marked in the inset of (b), which shows $v$ at the central cross-section as a function of time.
(d) Torque--rotation loop under the same conditions as in (b) and (c).
The enclosed area gives the extractable work per cycle, $W_\mathrm{cyc}$.
(e) Extractable work per cycle $W_\mathrm{cyc}$ as a function of the pre-twist angle $\theta_0$ for three values of the applied traction magnitude $\tau$.
}
\label{fig5}
\end{figure*}

Finally, we examine whether a pre-twisted BZ gel can do net mechanical work on its surroundings.
To this end, we use the domain $\Omega$ in Sec. 3.2 and apply two pairs of opposing surface tractions of magnitude $\tau$ on the four square regions, $\Gamma_{Y_{\pm}}$ and $\Gamma_{Z_{\pm}}$, with a side length of $0.1$ around the points $p\in \{Y_{\pm}, Z_{\pm}\}$, so that the deformation due to the applied traction is negligible compared to the autonomous deformation.
The torque produced by the forces at $Y_{\pm}$ is then evaluated as $M_Y= b_Y \lvert P_{Y_{+}}\rvert$, where $\lvert P_{Y_{\pm}}\rvert=\lvert \int_{\Gamma_{Y_{\pm}}} \bm{t} dS\rvert$ is the magnitude of the resultant force on the corresponding patch and $b_Y$ is now interpreted as the moment arm (\figref{fig5}(a)).
Similarly, the torque for $Z_{\pm}$ is evaluated as $M_Z=b_Z \lvert P_{Z_{+}}\rvert$, resulting in the total torque applied to the system $M=M_Y+M_Z$.

The numerical simulation under this setup revealed distinct temporal responses of the torque $M$ and the rotation angle $\Delta\theta$.
\figref{fig5}(b) and (c) show the results for $\tau/\mu_0=10^{-3}$ and a pre-twist angle of $\theta_0=2\pi$, with the markers (i)--(v) corresponding to the times marked in the inset of (b), which shows $v$ at the central cross-section as a function of time.
As shown in \figref{fig5}(b), the trajectory in the $v$--$M$ plane moves back and forth along the same straight line.
This is because the torque is determined by the applied resultant forces and their moment arms: the former retains nearly constant value by definition, whereas the latter varies approximately linearly on the concentration $v$ at the loading point.
By contrast, as shown in \figref{fig5}(c), the trajectory in the $v$--$\Delta\theta$ plane forms a closed loop, indicating that different rotation angles occur at the same concentration.
Even when the concentration at the loading point is the same, its distribution differs depending on whether the point lies on the leading or trailing side of the chemical wave, resulting in different rotation angles.
The torque $M$, however, has an approximately one-to-one correspondence with the concentration at the loading point and thus takes nearly the same value in these two cases.
Consequently, different rotation angles occur at the same torque as the local concentration rises and falls, making the relationship between torque and rotation angle multivalued as well (\figref{fig5}(d)).

The work done by the BZ gel against the external torque during one cycle of autonomous deformation can be evaluated as $W_\mathrm{cyc}=\oint M d(\Delta\theta)$, corresponding to the area enclosed by the trajectory in the torque--rotation angle plane.
Mechanical work can therefore be extracted under these conditions.
Figure~\ref{fig5}(e) shows the work per cycle $W_\mathrm{cyc}$ for different pre-twist angles $\theta_0$ and traction magnitudes $\tau$.
Over the range of pre-twisted angle and small traction magnitudes examined in \figref{fig5}(e), the extractable work increases monotonically with both $\theta_0$ and $\tau$, approximately following the scaling relation $W_\mathrm{cyc}\sim\theta_0\tau$, with small deviations due to nonlinearity.
This relation suggests that the work extracted from the autonomous deformation of a pre-twisted BZ gel can be controlled through the imposed boundary conditions.

\section{Conclusion}
\label{sec:conclusions}

In this study, we clarified how twist is redistributed in pre-twisted BZ gels and how their periodic rotation can generate net mechanical work.
Finite element simulations using one-way coupling between the reaction--diffusion and growth mechanics models qualitatively reproduced the experimentally observed local twist deformation in synchrony with chemical waves.
Theoretical analysis showed that whether the swollen region gains or loses local twist is determined by the competing effects of cross-sectional expansion and material softening on torsional rigidity.
For the adopted softening law, the reduced two-region model yields a threshold at $s=-4$: over-twisting occurs for $s<-4$, where softening dominates, and under-twisting for $s>-4$.
Under the loading conditions considered here, torque depends on local swelling at the loading point, whereas the rotation angle depends on the spatial distribution of swelling between the fixed end and that point.
This difference produces a torque--rotation angle loop with nonzero enclosed area, yielding net mechanical work over each cycle.

Beyond BZ gels, these findings have implications for the design of soft actuators driven by external inputs.
As demonstrated here, local isotropic deformation induced by an input can perturb the mechanical equilibrium of a pre-strained structure, leading to anisotropic deformation of the structure as a whole and potentially enabling mechanical work extraction.
Thus, alongside the use of materials with distinctive responses, the mechanical state established by structural design and boundary conditions can provide additional design freedom for introducing new functions.

\paragraph{Funding}
This work was supported by the Japan Society for the Promotion of Science, KAKENHI grant number 23K13221.

\paragraph{Declaration of generative AI and AI-assisted technologies in the manuscript preparation process}
During the preparation of this work, the authors used ChatGPT and Codex (OpenAI) for coding assistance, English translation, language editing, and discussions on the structure of the manuscript.
After using this tool/service, the authors reviewed and edited the content as needed and take full responsibility for the content of the published article.


\end{document}